\documentclass{article}

\usepackage{arxiv}

\usepackage[utf8]{inputenc} 
\usepackage[T1]{fontenc}    
\usepackage{hyperref}       
\usepackage{url}            
\usepackage{booktabs}       
\usepackage{amsfonts}       
\usepackage{nicefrac}       
\usepackage{microtype}      
\usepackage{lipsum}		
\usepackage{graphicx}
\usepackage{natbib}
\usepackage{doi}
\usepackage{float}
\usepackage{subfigure}
\newcommand{\bmhead}[1]{\section*{#1}}

\title{Multiplex Climate Network Analysis for Exploring Multivariate El Ni\~no Dynamics}

\author{ \href{https://orcid.org/0009-0004-8839-8670}{\includegraphics[scale=0.06]{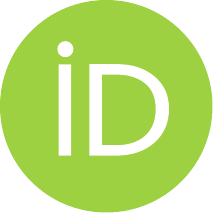}\hspace{1mm}Pooja Jain}\\
	Department of Physics and Astrophysics \\
    University of Delhi\\
    Delhi, India-110007.\\
	\And
	\href{https://orcid.org/0000-0002-2482-1650}{\includegraphics[scale=0.06]{orcid.pdf}\hspace{1mm}Nivedita Deo} \\
	Department of Physics and Astrophysics \\
    University of Delhi\\
    Delhi, India-110007.\\
	\texttt{ndeo@physics.du.ac.in} \\
}

\renewcommand{\shorttitle}{El Ni\~no Climate Multiplex Network}

\hypersetup{
pdftitle={A template for the arxiv style},
pdfsubject={q-bio.NC, q-bio.QM},
pdfauthor={David S.~Hippocampus, Elias D.~Striatum},
pdfkeywords={Multiplex Networks, El Nino Climate Phenomena.},
}

\begin{document}
\maketitle

\begin{abstract}
	El Niño arises from variations in the coupling between atmospheric and oceanic processes across the tropical Pacific. By integrating sea surface temperature, specific humidity, and horizontal wind speed into yearly multiplex networks, we show that pairwise variable interactions yield deeper insight than single-variable analyses. We construct the annual multiplex networks using correlation matrices for each variable. A multiplex null model using random data matrices for all variables is developed, and the threshold is set to preserve only significant interactions.  Our investigation of multiplex topological properties—such as multilinks and link overlap—reveals that pairing sea surface temperature with specific humidity, and specific humidity with horizontal wind speed, undergoes distinct transitions from indicator years to El Niño years, establishing these pairs as the most effective combinations for monitoring El Niño. Furthermore, assessing multidegree and clustering coefficients across variable permutations identifies the key equatorial and tropical hotspots governing this coupled climate system. These findings suggest that multiplex climate networks are able to effectively capture ocean–atmosphere interactions and identify critical variable combinations and regions linked to El Niño variability.
\end{abstract}

\section{\label{sec:level1}Introduction: El Ni\~no Phenomena }
The climate is changing rapidly and significantly affecting our daily lives, making it of prime importance to study this field in current times. El Niño is a climatic phenomenon that triggers or intensifies weather extremes worldwide. During this event, a notable increase in sea surface temperature (SST) is observed in the eastern tropical and equatorial Pacific Ocean. 
This phenomenon is attributed to fluctuations in various factors, including the Southern Oscillation (SO). Specifically, the variation in surface pressure between the eastern Pacific, near Tahiti, and the western tropical Pacific, near Darwin, Australia, occurs in an opposing manner. When the surface pressure in Darwin is elevated above its typical levels, it corresponds to a decrease in surface pressure in Tahiti. This situation corresponds to the positive phase of the Southern Oscillation, resulting in a diminished prevalence of the easterly trade winds \cite{bib1}.
During this time, the tropical Pacific Ocean's sea surface temperature increases, and the rainfall distribution in places near the Pacific changes. So, understanding these variables and the relationship between their dynamics is crucial for studying this climatic phenomenon. 

We treat the climate as a complex system, so that the statistical approaches of complex systems can be applied to the climate phenomena. A considerable amount of research has been done to study and predict this phenomenon, so much so that El Niño has become a basis for studying climate change.
Data availability and its importance in the extreme weather patterns and global economy  have led to a spike in research in this sector \cite{bib2, bib3, bib4}
. For El Niño, the climate network is analysed and network statistics have been studied by using only Sea Surface Temperature (SST) as the variable \cite{bib5, bib6, bib7, bib8, bib9, bib10, bib11}. In the literature, the study conducted by \cite{bib5} examined the alterations in network structure within regions impacted by El Niño. Similarly, \cite{bib6} investigated the topology of networks associated with both El Niño and La Niña phenomena. Furthermore, studies \cite{bib7} and \cite{bib8} concentrated on forecasting El Niño events by employing various network mechanisms. Additionally, \cite{bib11} utilised eigenvalue statistics alongside a complex network approach (a combination of two approaches) to enhance the understanding and predictions of this climatic phenomenon.
Some recent work has also been done to study the impact of El Niño on droughts in Southeast Asia \cite{bib12}.

We introduce an innovative approach to studying any climate phenomenon, which incorporates the dependency of multiple variables. 
We propose that instead of studying one property at a time, studying different properties controlling the El Niño together will help us enrich our understanding of this phenomenon. Consequently, we adopt a multiplex network platform  
to address a climatic phenomenon. 
Both multilayer and multiplex network approaches have been employed in other fields where systems rely on multiple variables, allowing the examination of the collective effects of all properties \cite{bib13,bib14, bib15, bib16}. There has been an elegant study of interacting coupled climate subnetworks in  
\cite{bib17}. 
Here, we focus on an integrated approach to the El Niño climate phenomena and its dynamics, by combining three key variables (sea surface temperature (SST), specific humidity (SH), and eastward horizontal component of wind speed at 10 m from the surface (U-Wind)) that affect the onset of this phenomenon in the tropical Pacific region. To achieve this goal, we consider a layered network where each layer represents a variable, and there are no cross-layer links between the layers, this kind of networks are called multiplex network. We compute specific multiplex statistics (multilink, link overlap, multidegree, and multi-clustering coefficient) for these networks. These statistics reveal intriguing patterns and relationships that were not apparent in the single-layer network analysis. By examining how different properties interact across layers, we can gain insights into the overall behavior and resilience of the complex system.


\section{\label{sec2:level1} Data and Methodology}
We want to study the dependency and effects of El Ni\~no on SST, SH, and U-Wind by a data-driven approach. This utilizes data to uncover hidden patterns, structures, and relationships from these climatic variables. So, we downloaded data for all three variables from ``ERA5 hourly data on single levels" at ECMWF's Climate Data Store for the years 1940-2025 at time 12:00 for each day \cite{bib18}. It has a resolution of $(0.25^0, 0.25^0)$ in both latitude and longitude. We have taken one time step as one day, giving a time series of 365 steps for a year (for the leap years, the last day of that year is removed).  \\
During this time period, there has been 15 El Niño episodes as per the ENSO baseline and the ONI-based predictors. 

\subsection{Basic data statistics}
\begin{figure}[h]
    \centering
    \includegraphics[width=40mm]{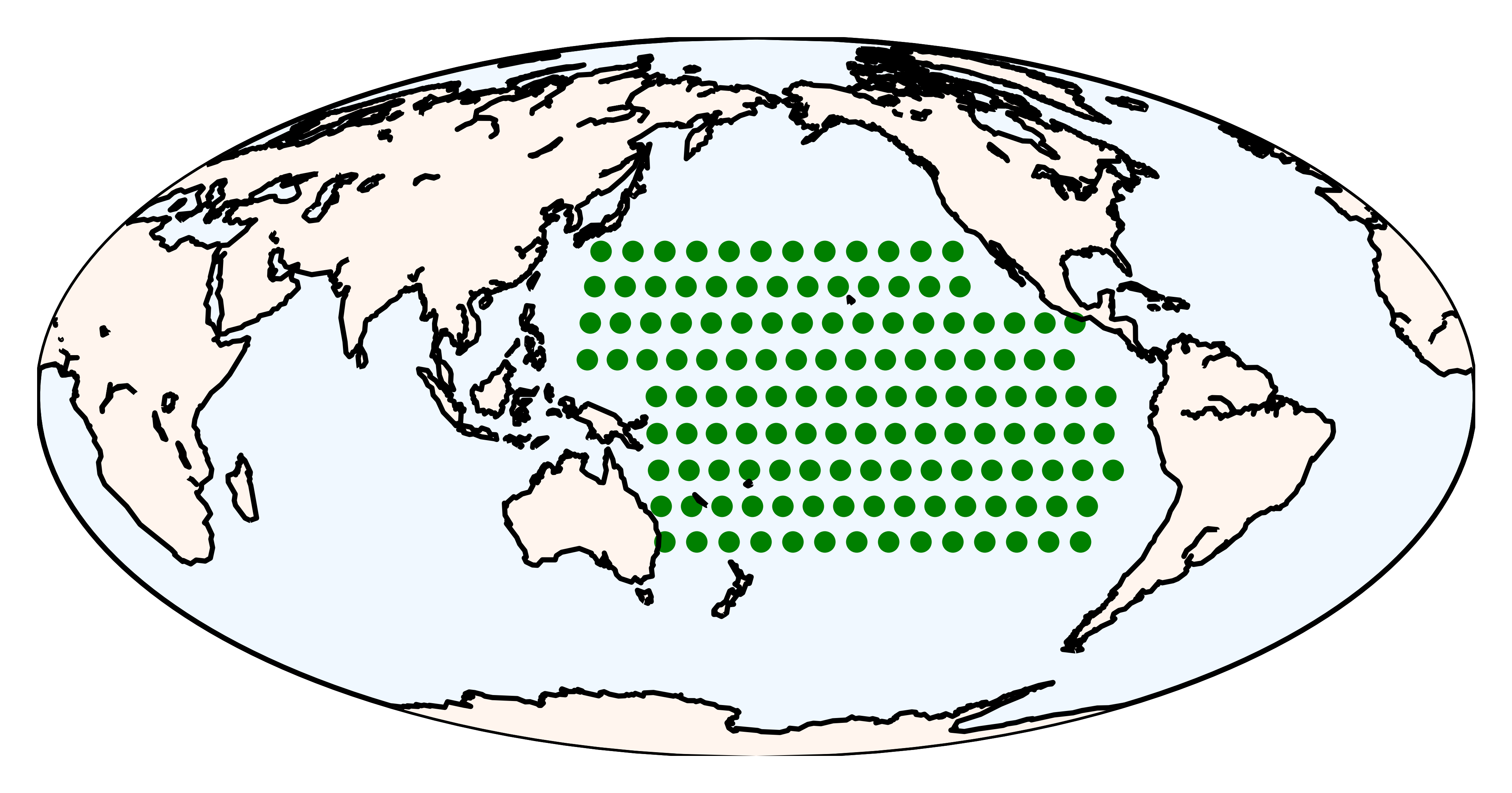}
    \caption{136 geographical locations selected for the analysis of the system are shown in this figure.}
    \label{fig:1}
\end{figure}

We use the tropical Pacific Ocean as our region of study, as El Niño events occur in this region.
We filter the geographical locations in the selected region, with a resolution of $r_0=7.5^{0}$ such that the area covered by each node is the same, irrespective of the fact that the node is near equator or poles (i.e., all points are almost homogeneously scattered).  The latitudinal coordinates of nodes are found by $l = mr_0 $ where $m \in [-4,4]$, giving latitudes in the range $(30^0 N, 30^0S)$, and the number of node locations corresponding to a latitude is given by
$n_m = n_0 cos(m*r_0)$
where $n_0$ is the number of nodes on the equator \cite{bib9, bib10}. The number of nodes corresponding to each latitude is scattered at equal distances at the given latitude. 
Then, from all these nodes, we select the nodes that lie only in the Pacific Ocean region, giving us a total of 136 locations, as shown in Fig. \ref{fig:1}. We have 136 nodes, and we analyse these three variables (SST, SH, and U-Wind) yearly. So, the size of our data matrix is $(136 \times 365)$.

 Then, we calculate the anomaly values and correlation coefficient for all the climatic variables to make a multiplex.
\subsection{Anomaly Calculation}
The anomaly values show the deviation of a quantity from its mean value. In this analysis, when calculating the anomaly of a year, we take the mean of the quantity for the last 30 years, including that year.  
The anomaly values for each of the variables are calculated using the equation below
 \begin{equation} {A}_{i}^{y, \alpha}(d) = \frac{\tilde{A}_{i}^{y, \alpha}(d) - mean[\tilde{A}_{i}^{y, \alpha}(d)]}{ std[\tilde{A}_{i}^{y,\alpha}(d)]} \end{equation}
where for the climatic variable $\alpha$, daily $mean[\tilde{A}_{i}^{y, \alpha}(d)]= \frac{1}{30} \sum_{t=y-30}^{t=y} \tilde{A}_i^{t,\alpha}(d)$ is the mean value of the quantity $\tilde{A}_{i}^{y, \alpha}(d)$ for a day $d$ in year $y$ at $i^{th}$ node calculated using the climatology of the day $d$ for the last 30 years, and $std[\tilde{A}_{i}^{y,\alpha}(d)]= \frac{1}{30} \sqrt{\sum_{t=y-30}^{t=y}( \tilde{A}_i^{t,\alpha}(d)- mean[\tilde{A}_{i}^{y, \alpha}(d)])^2}$ is the standard deviation for a day $d$ in year $y$ at $i^{th}$ node location. Note that the mean and standard deviations are calculated using the last 30 years of data \cite{bib19}. Hence, we analyze data for 57 years (1969 to 2025, including 1969).

\subsection{Correlation coefficient}
We then calculate Pearson's correlation between all nodes for each property individually to study how any two nodes are related when examining a yearly window (365 days) for a specific property, $\alpha$. It is represented by $C_{ij}^{y,\alpha}$  and is calculated using equation (\ref{corr}).
\begin{equation} C_{ij}^{y, \alpha} = \frac{<A_i^{y,\alpha} A_j^{y,\alpha}> - <A_i^{y,\alpha}> <A_j^{y,\alpha}>}{\sigma_{i}^{y,\alpha} \sigma_j^{y,\alpha}} 
 \label{corr}\end{equation}
where $\sigma_i^{y,\alpha} , \sigma_j^{y,\alpha}$ are standard deviations at node $i, j$ for the year $y$ and property $\alpha$.
\begin{figure}[h]
    \begin{tabular*}
        {\linewidth}{@{\extracolsep{0pt}} p{1.0cm} cccc }
      \hline 
      Year& SST & SP & SH & U-Wind\\
      \hline
     \vspace{-1cm} 1980 & \includegraphics[width=32mm,height=20mm]{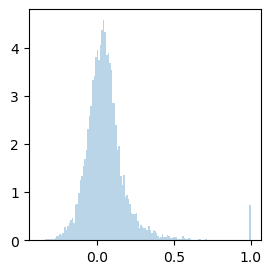} & \includegraphics[width=32mm,height=20mm]{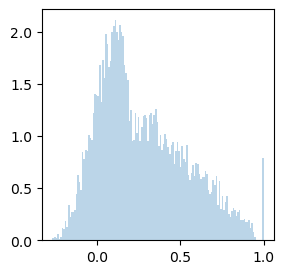} & \includegraphics[width=32mm,height=20mm]{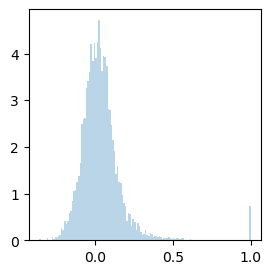} & \includegraphics[width=32mm,height=20mm]{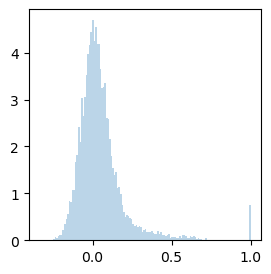} \\
      \hline \vspace{-1cm}
      1981 & \includegraphics[width=32mm,height=20mm]{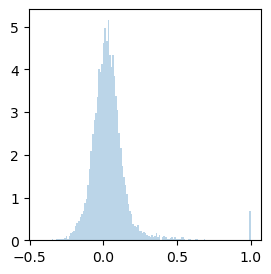} & \includegraphics[width=32mm,height=20mm]{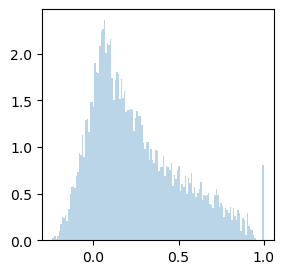} & \includegraphics[width=32mm,height=20mm]{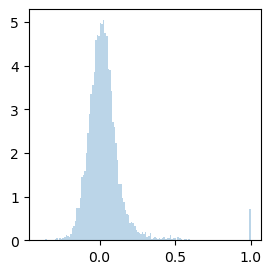} & \includegraphics[width=32mm,height=20mm]{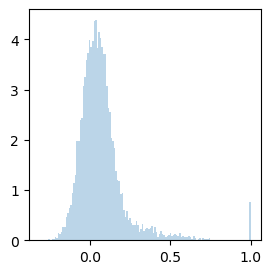} \\
\hline
\vspace{-1cm} 1982 &
\includegraphics[width=32mm,height=20mm]{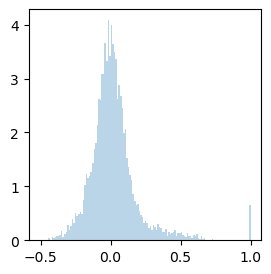} & \includegraphics[width=32mm,height=20mm]{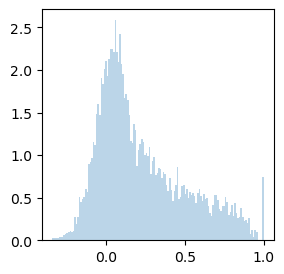} & \includegraphics[width=32mm,height=20mm]{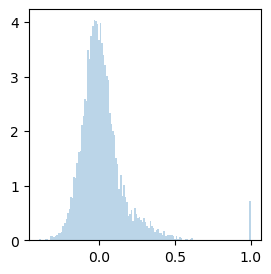} & \includegraphics[width=32mm,height=20mm]{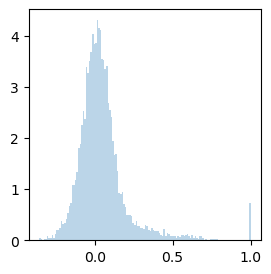} \\
      \hline
    \end{tabular*}
\caption{The density distribution plot of variables (SST, SP, SH, U-Wind) during an El Niño episode, along with its normal and indicator years. The density distribution for pressure is wider than the others. Hence, using a single threshold for all four variables may not yield physically meaningful results due to SP's high density distribution.  Therefore, only SST, SH, and U Wind are used for multiplex.}
\label{fig:2}
\end{figure}

Using these yearly correlation matrices for non-overlapping windows for all variables, we make threshold networks such that if the value of $C_{ij}^{y,\alpha}$ is greater than a certain threshold, there is a link between two nodes $i,j$. If we increase the threshold, the number of connections will decrease. So, by increasing the threshold, only the most significant links remain. 
We determined the least threshold value to guarantee the presence of solely significant interactions.  For this, we make random matrices of size  $(136 \times 365)$, the null model, and then find the maximum of the correlation matrices for the random data matrix for all variables, $max[C_{ij}^{y,random,\alpha}]$. The threshold of the climate multiplex network is set to be greater than $max[C_{ij}^{y,random}]$ \cite{bib16} so that we only study the non-random significant interactions in our analysis. Hence, we study the multiplex network for $C_{ij}^{y,\alpha} > 0.2 $, as $max[C_{ij}^{y,random,\alpha}] =0.2$. So, for this analysis, we use thresholds from 0.2 to 0.8.


We have studied networks of individual variables for the 57 years using yearly windows. We did the individual layer analysis for 4 variables (SST, Surface Pressure (SP), SH and U-Wind), and found that the characteristics of SP variable vary significantly from the other three variables, which can be seen in Fig. \ref{fig:2}. This figure gives the density distribution of $C_{ij}^{y,\alpha}$ for different variables for the El Niño year 1982 with its preceding indicator and normal year. 

If a common correlation threshold from the null model ($max[C_{ij}^{y,random,\alpha}]$) is applied to variables (SST, SP, SH and U Wind) which have different correlation distributions, especially with the much denser SP layer (Fig. \ref{fig:2}) and does not follow the random matrix universality of the nearest-neighbour spacing distribution, the multilink counts, overlap, multidegree, and clustering may largely reflect layer density rather than physically meaningful coupling. Hence, only the variables SST, SH, and U Wind, which do not have markedly different correlation distributions are kept for constructing the multiplex model. 
\section{Multiplex Network}
We study the complex system in the form of a multiplex, a network of multiple layers $G=(G_1,\cdots,  G_{\alpha}, \cdots, G_L)$, where each layer represents an individual variable $\alpha$ with the total number of layers/variables being $L$. Here, we have 3 variables represented by 3 layers. These layers are arranged as SST $(G_1)$, SH $(G_2)$, and U-Wind $(G_3)$, respectively. So, the links between two nodes $i$ and $j$ within a layer $\alpha$ are given by a value $m_{ij}^{\alpha}$ that is either one or zero, depending on whether there is a link between them. The multilink between any two locations $i,j$ is given by   $\vec{m}_{ij} 
= (m^1_{ij},m^2_{ij}, m^3_{ij}) $, where $m^{\alpha}_{ij}$ represents the link between $i,j$ for layer $\alpha$. All possible combinations for $\vec{m}$, i.e., $(2^3)$ in number, are presented as a set of
$m-values= \{m\}=\{000, 001, 010, 011, 100, 101, 110, 111 \}$. Suppose for the first two layers (SST, SH) there is no link for a combination of $i, j$. For the same two nodes, $ i$ and $ j$, there is a link for the remaining one layer (U-Wind). Then, for the $i,j$ nodes, the value of multilink 001 is equal to 1, and the value of all other multilinks is zero.

We develop a framework for understanding the dynamics of multiplex networks by analysing the relationships among all three variables and their interactions over time, utilising yearly windows.

\subsection{Multi-adjacency Matrix}
Multi-adjacency matrices are calculated using the adjacency matrices of each property. These multi-adjacency matrices represent the connections in a multiplex network similar to the adjacency matrix in a simple network,

\begin{equation} 	A_{ij}^{y,\vec{m}} = \Pi_{\alpha =1}^ L [a_{ij}^{y,\alpha}m^{\alpha}+ (1-a_{ij}^{y,\alpha})(1-m^{\alpha})] \label{multiadjacency_equation}\end{equation}
where, $\vec{m}$ is equal to $[m^{\alpha}] \ \forall \ \alpha \in (1,3) $ representing three values, from the combinations given above in $m-values =[000, 001, ..., 100, 101, ... 111]$, and $a_{ij}^{y,\alpha}$ represents elements of the adjacency matrix of the property $\alpha$. Here, $a_{ij}^{y,\alpha} =1$, if $C_{ij}^{y, \alpha}> \theta $ for the layer $\alpha$, otherwise it is zero. For example, lets calculate $A_{12}^{y,110}$ using eq. \ref{multiadjacency_equation}, just imagine there is a link between nodes 1 and 2 for layer 1 and 2 and no link for layer 3. Then,$A_{12}^{y,110}=[1*1+(1-1)*(1-1)]\times[1*1+(1-1)*(1-1)]\times[0*0+(1-0)*(1-0)]=1 $. So, the value of this element is 1 and $A_{12}^{y,\vec{m}}=0$ for $m\neq110$ ( i.e., for all other m values $A_{12}^{y,m\neq 110}$ will be zero).   
\subsection{Number of Multilinks}
\begin{figure}[H]
  \centering
\subfigure[]{\includegraphics[scale=0.3]{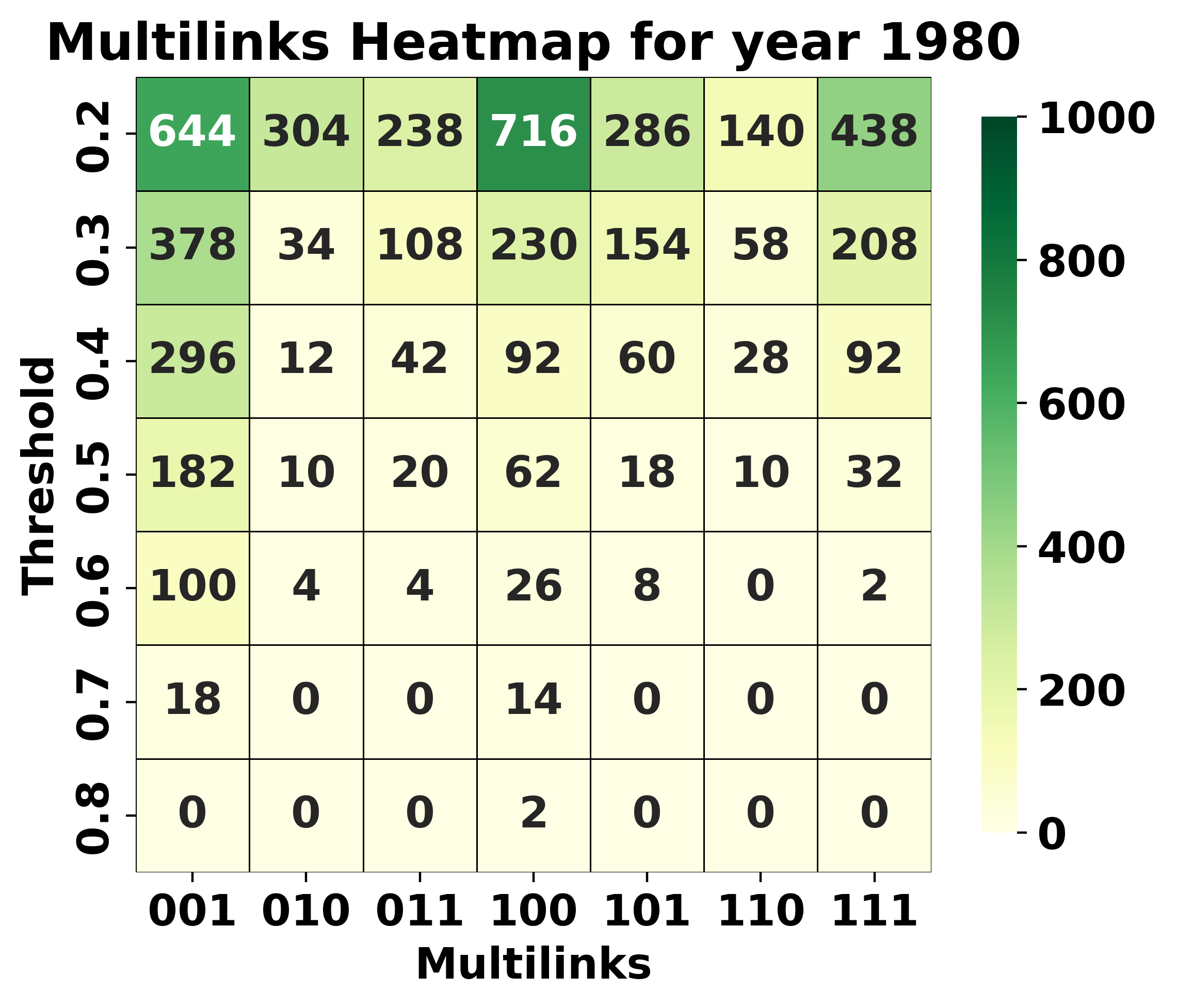}} \quad
\subfigure[]{\includegraphics[scale=0.3]{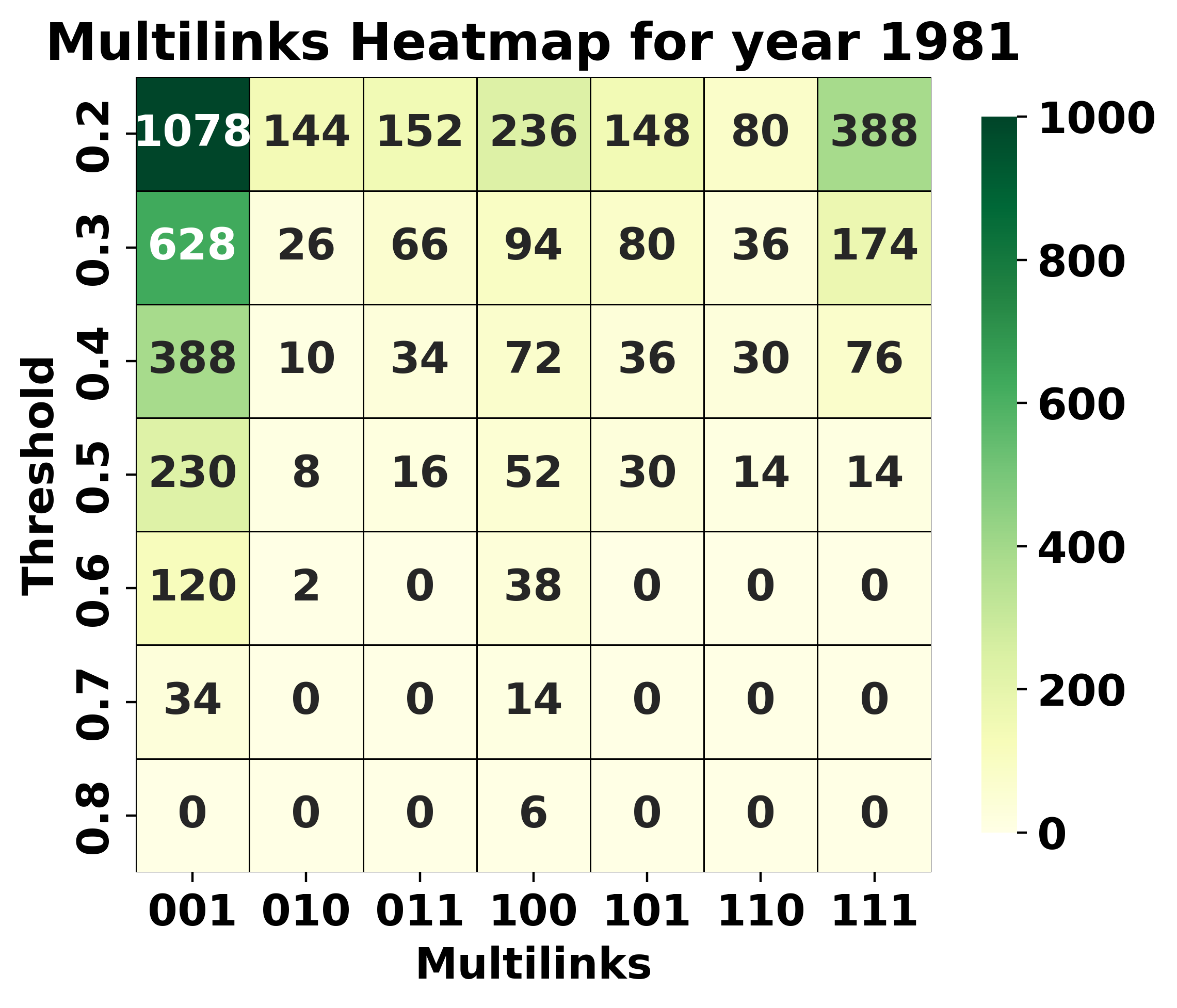}}\quad
\subfigure[]{\includegraphics[scale=0.3]{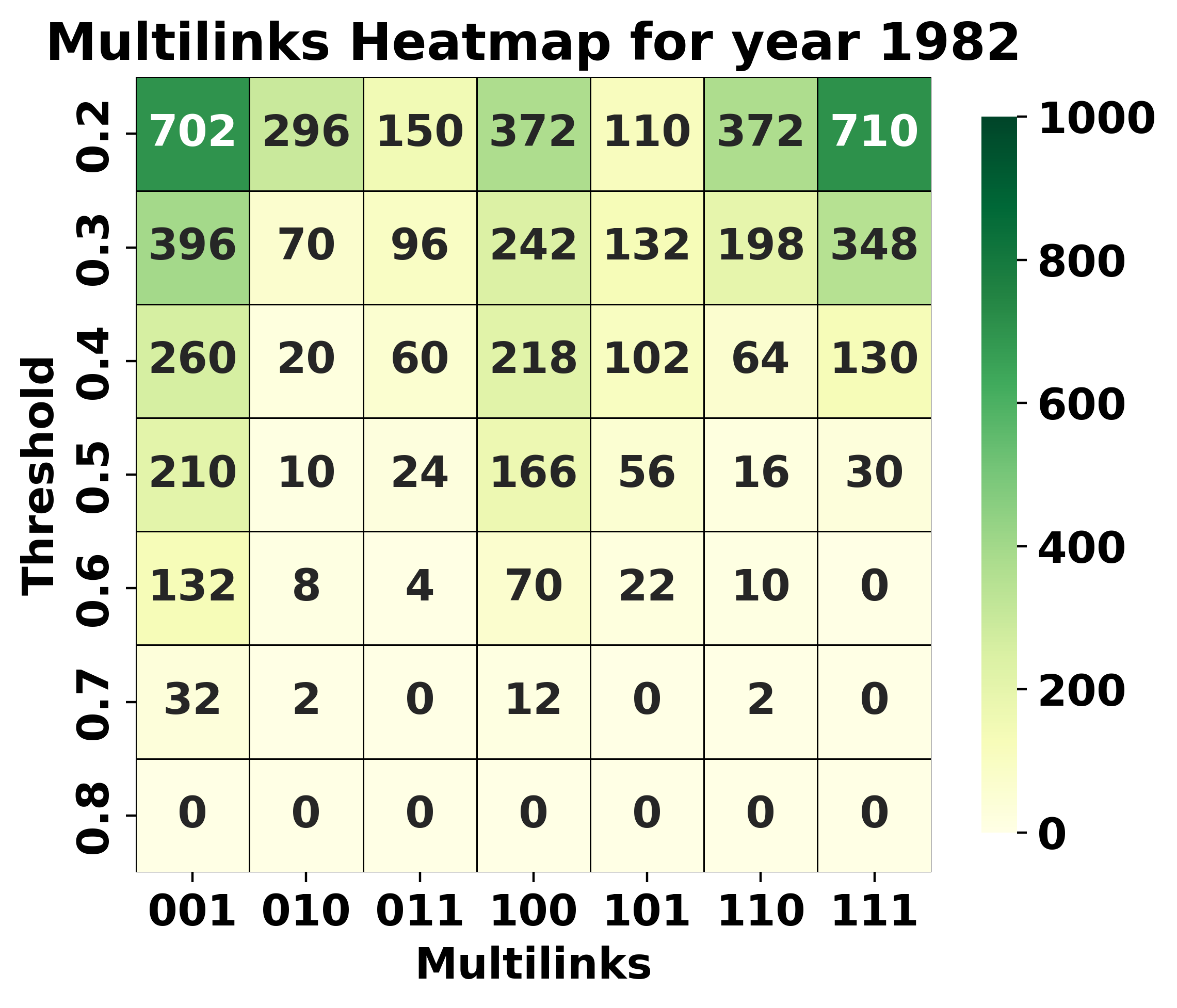}}

\caption{Figure depicts the El Ni\~no phenomenon of the year 1982 for the number of multilinks vs thresholds (0.2 to 0.8) with 1981 as indicator year and 1980 as a normal year. For $m-values = [110, 100, 011]$, the multilink values show a pattern which follows the El Ni\~no phenomena. Its values decrease for the indicator year and again increase for the El Ni\~no year. The 110 shows this trend for all the El Ni\~no episodes in the period of (1969-2025) except for the weak episode years (1991, 2004 \& 2009).}
\label{fig:3}
\end{figure}

Multilink between any two nodes is defined by $\vec{m_{ij}}$, a vector with 3 components $[m_{ij}^{\alpha}]$, where $m_{ij}^{\alpha}$ has a value of 1 if there is a link between two nodes $i$ and $j$ for a layer $\alpha$ and 0 otherwise. So, the total number of multilinks for a combination of $[m^{\alpha}]$ is given by 
 $N^{y,\vec{m}} = \sum_{i=1,j>i}^{136}A_{ij}^{y,\vec{m}}$.
 We calculate the number of multilinks for different thresholds in the range (0.2 to 0.8) \cite{bib16}. Fig. \ref{fig:3} represents the variation in number of multilinks with different threshold from the normal year (1980) to the indicator year (1981) to the El Ni\~no episode (1982).  

The dynamics of the climate phenomenon is thus studied by observing the changes in the number of multilinks when shifting the window yearly.
From this analysis, it is clear that the results are very sensitive to thresholds. We observed that to clearly study differences/sensitivity (from indicator to El Ni\~no year) in multiplex networks, thresholds of 0.2 or 0.3 are most effective (the difference 710-388 = 322; 348-174=174), while the higher ones are insensitive (0).

\begin{figure}[H]
    \centering
\includegraphics[scale=0.7]{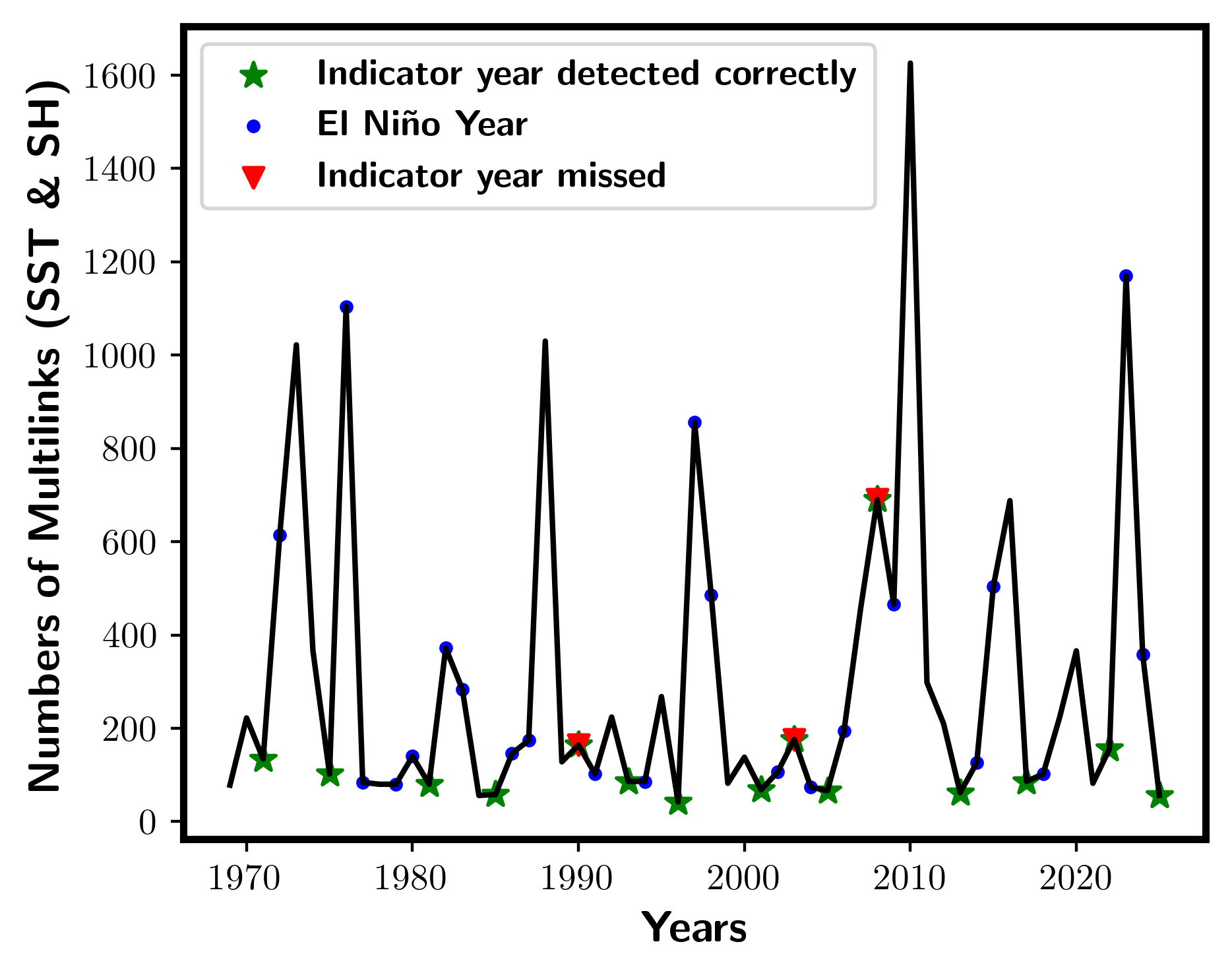}
    \caption{ Figure represents the trend chart for the multilink  110 over different years There is a decrease in the indicator year, which subsequently increases in the El Niño year. This trend is followed by 12/15 episodes while the three missed episodes correspond to the weak El Ni\~no.}
    \label{fig:4}
\end{figure}

We observe a distinct pattern in the multilink heatmap indicating that the multilink values for combinations 110, 011, and 100 experience a decline in the year preceding an El Niño occurrence, which serves as an early warning signal. Subsequently, these values rise again during El Niño episodes, highlighting a pattern between the number of multilinks and the climatic phenomena. A similar pattern can be seen for other El Ni\~no episodes too. 
  Note that 110 (SST \& SH) gives richer results for El Ni\~no as seen in Fig. \ref{fig:4}. The ones which were not predicted correctly are the ones when it was just after a strong La Ni\~na episode or the indicator year overlapped with the previous El Ni\~no episode. When examining other $m-values$, they do not adhere to a specific trend or pattern, which can be used to predict future events (in particular, the single-variable trends do not show such clear patterns). 
The number of missed episodes is higher and the number of multilinks for the indicator years fluctuates much more than in Fig \ref{fig:4}. Therefore, we can say that the combination of these two climatic variables provides a better insight into the dynamics of El Niño.  

\subsection{Link Overlap}
\begin{figure}[H]
\centering
\subfigure[]{\includegraphics[scale=0.3]{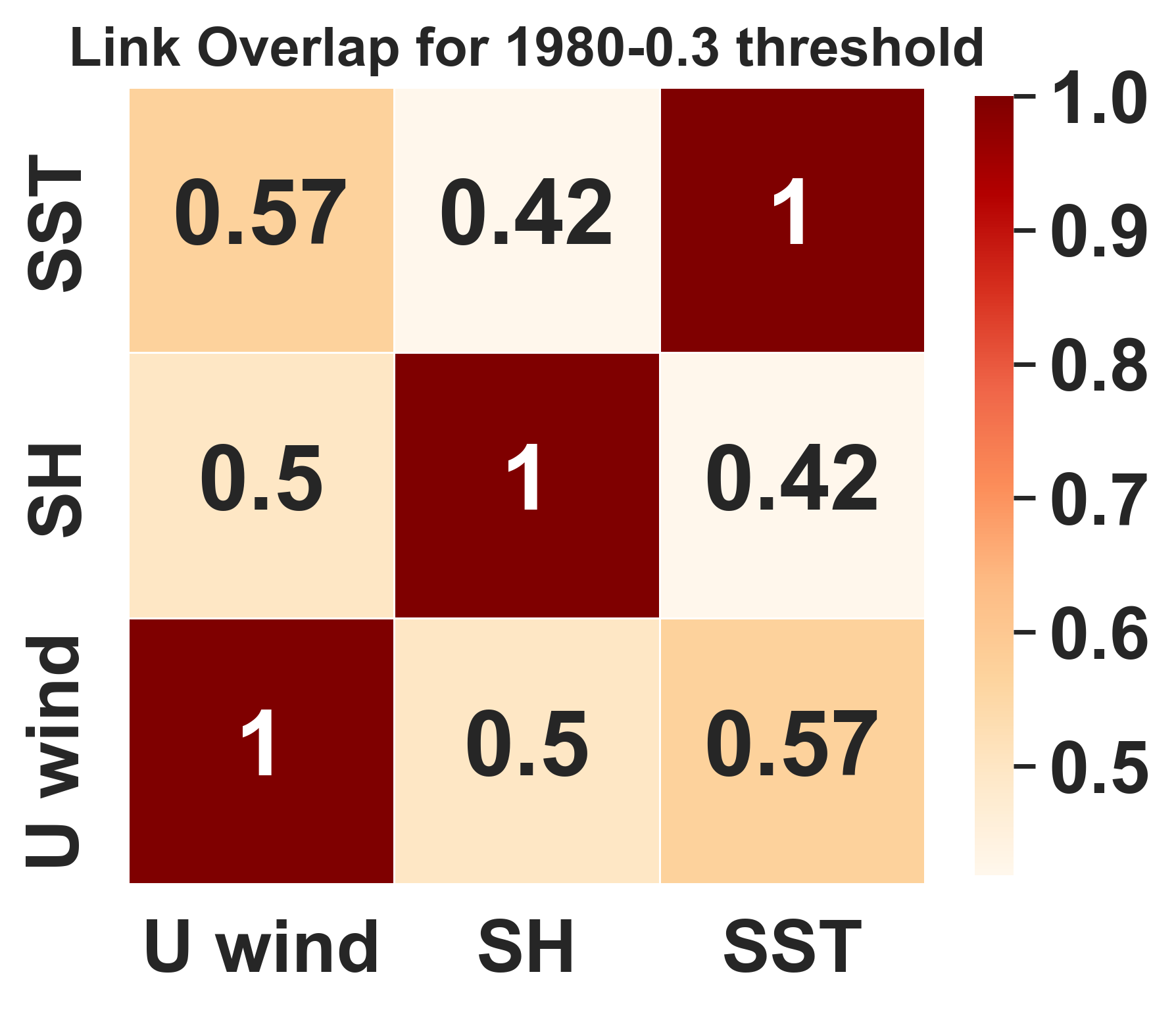}}
 \subfigure[]{
\includegraphics[scale=0.3]{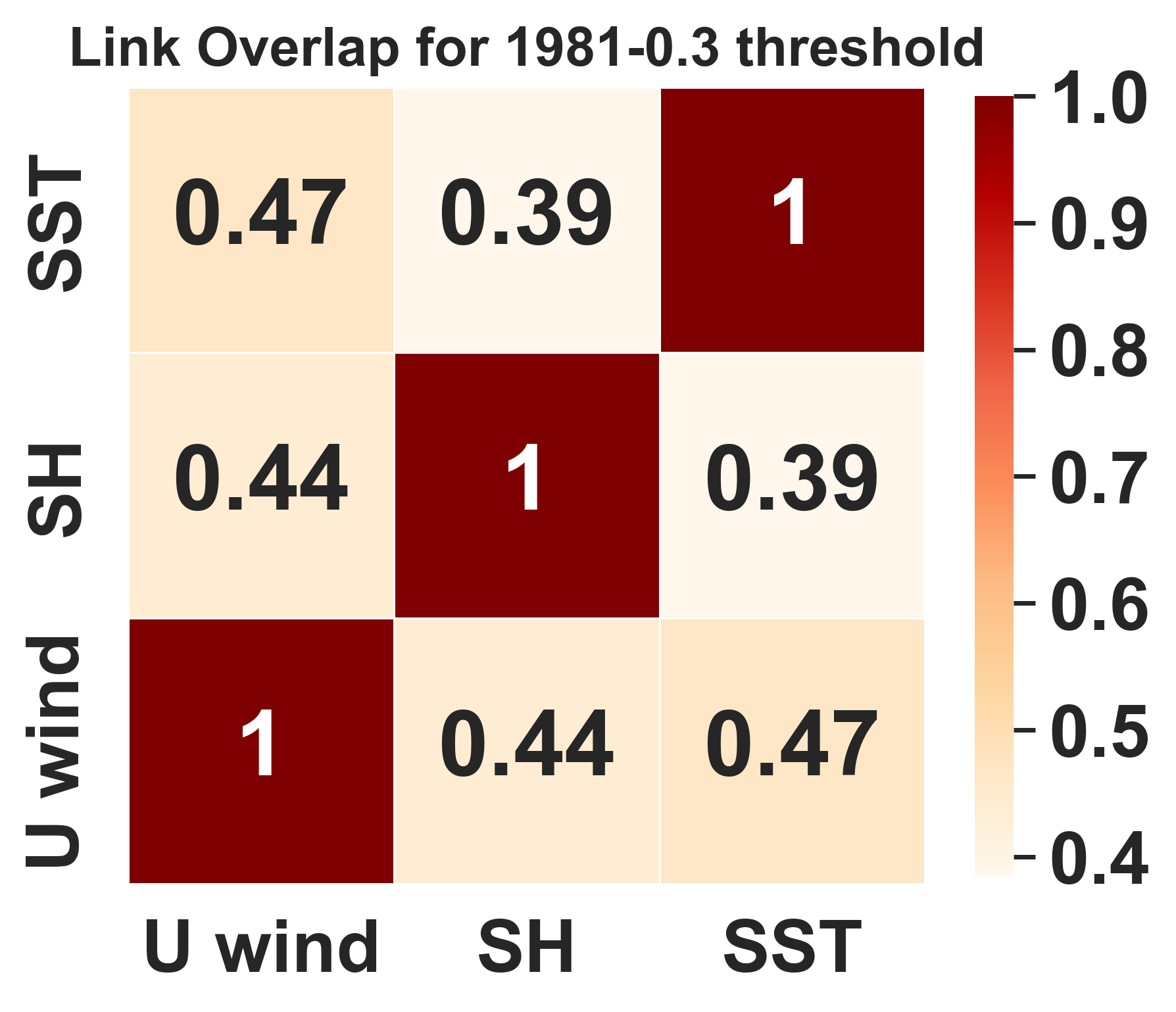}
}
\subfigure[]{
\includegraphics[scale=0.3]{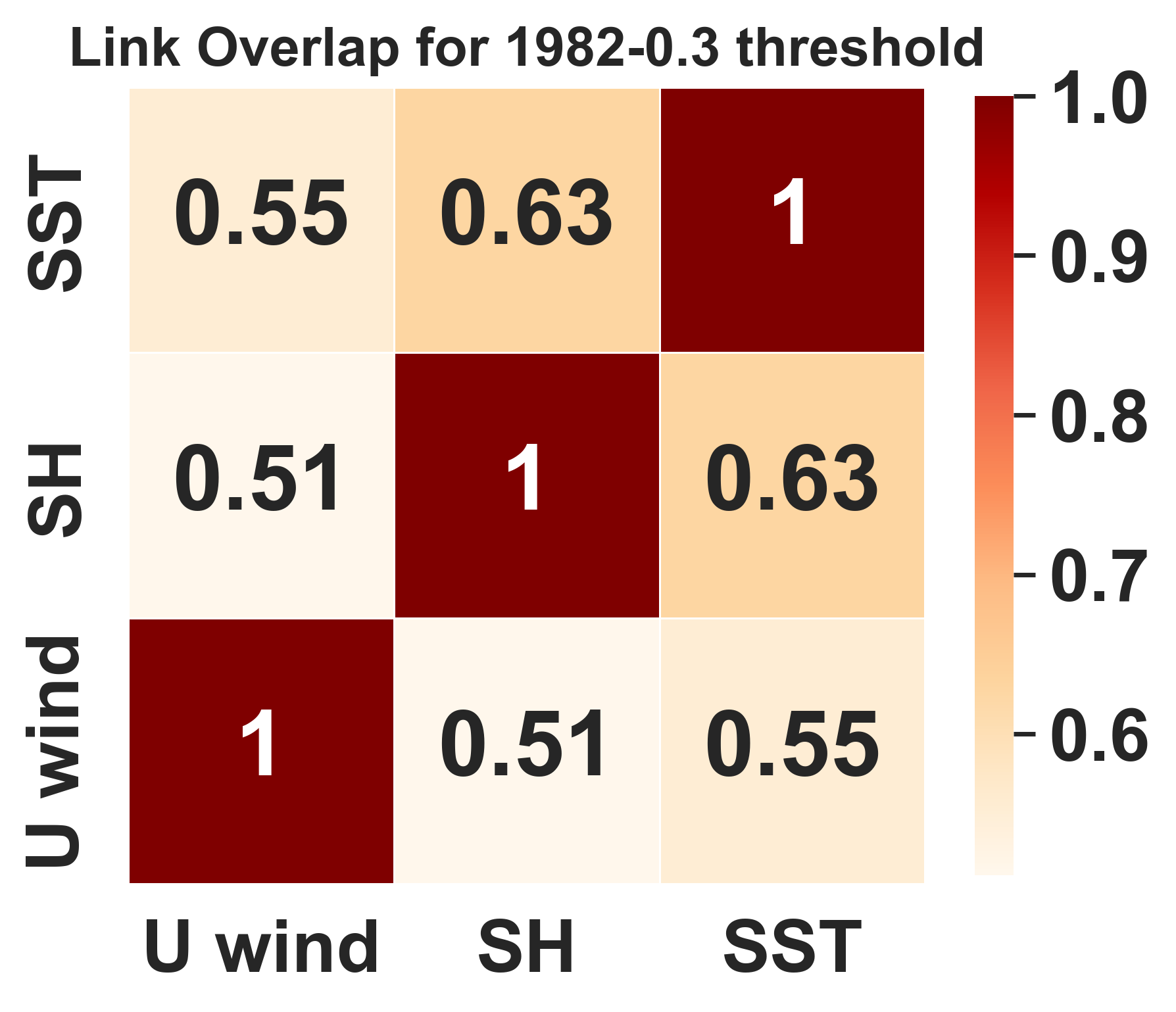}
}

\caption{ Figure reveals noteworthy trends in the analysis of interaction between different layers via Link overlap for years 1980,1981,1982 (Normal, Indicator and El Niño years, respectively).  Specifically, the overlap in links for Sea Surface Temperature (SST) and Specific Humidity (SH), as well as between SH and U Wind speed combinations, demonstrates a decline during the indicator year and during El Niño years, the overlap for the same combinations increases.}
\label{fig:5}
\end{figure}

Link overlap shows the ratio of overlapping links in the two layers to the total number of links in all layers \cite{bib19}. It is given by the formula (with a slight modification), 
\begin{equation}
   Link \ Overlap^{y,\alpha \beta}=  O^{y,\alpha \beta} 
   = 
    \frac{\sum_{i>j}{a_{i,j}^{y,\alpha}}{a_{i,j}^{y,\beta}}}{Q^y}
\end{equation}
    where, $\alpha \ \& \ \beta$ are two layers in the multiplex; $a_{ij}^{y,\alpha}$ denotes the adjacency matrix for the $\alpha^{th}$ layer; and 
\newline $Q^y=\frac{\sum_{\alpha=1}^3 \sum_{i>j} a_{i,j}^{y,\alpha}}{3}$ and $i>j$ is used to avoid overcounting. 
This analysis enables us to investigate which combinations of variables exhibit the greatest overlap. In this sense, there is an interconnection between the layers, though there is no link/connection between the nodes of different layers. Consequently, it reveals which two variables vary together (Fig. \ref{fig:5}).  

As link overlap gives the ratio of overlapping links, so from Fig. \ref{fig:5}, we observe that the link overlap between SST and SH, as well as between SH and U Wind, decreases during the indicator year, before increasing again in the El Niño year. This pattern is repeated by other El Ni\~no episodes too. Additionally, we can confirm the results of multilinks (Fig. \ref{fig:3}) as it has the same pattern as link overlap for the variable combinations SST-SH and SH-U Wind.  
The SST-SH combination follows this trend for most of the El Ni\~no episodes. The SH -U Wind combination also follows this pattern but for less number of episodes than the SST-SH combination. Hence, the SST-SH combination is most important for predicting the El Niño phenomenon out of all the combinations. 

\subsection{Multidegree}
Multidegree is the degree of a node for different $m-values$ at different thresholds, and is given by 
  $  d_i^{y,\vec{m}} = \sum_{j=1}^N{A_{ij}^{y,\vec{m}}}$;
where $A_{ij}^{y, \vec{m}}$ is the multi-adjacency matrix. It shows the influence of a node for a particular $\vec{m}$ combination in a yearly multiplex network \cite{bib19}.

\begin{figure}[H]
\centering
\begin{tabular}{ p{2cm} c @{}@{}c}
      \hline
 Years$(\rightarrow)$ $m-value(\downarrow)$  & 1981 (Indicator Year) - 0.2 threshold \ \  &  \ \ 1982 (El Ni\~no Year) - 0.2 threshold \\ \hline
    \vspace{-2cm} 110 \break (SST, SH) &  \vspace{-0.7cm} \includegraphics[width=55mm,height=35mm]{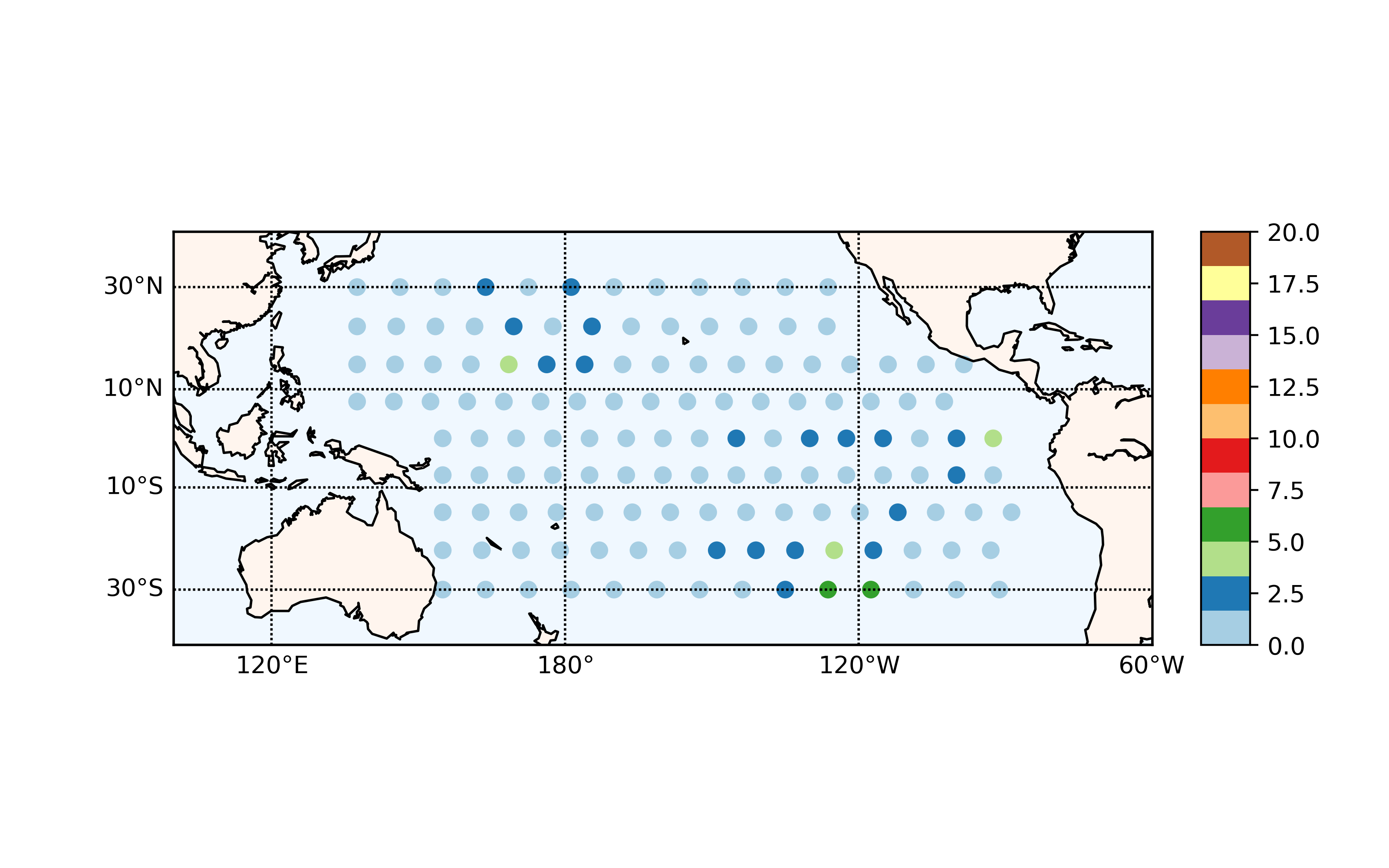} & \includegraphics[width=55mm,height=35mm]{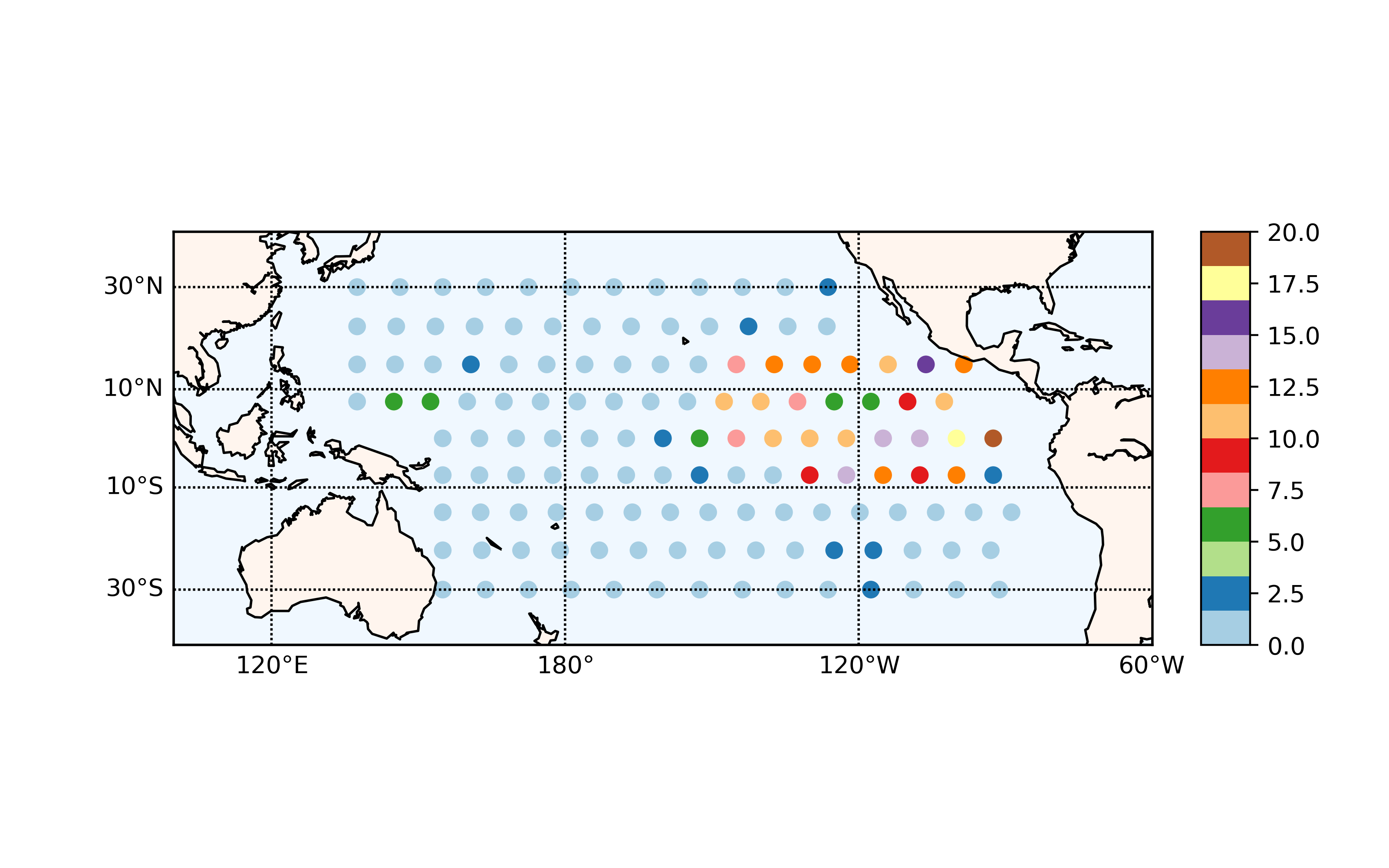} \\ \hline
     \vspace{-2cm} 011 \break (SH, Uwind) & \vspace{-0.7cm}\includegraphics[width=55mm,height=35mm]{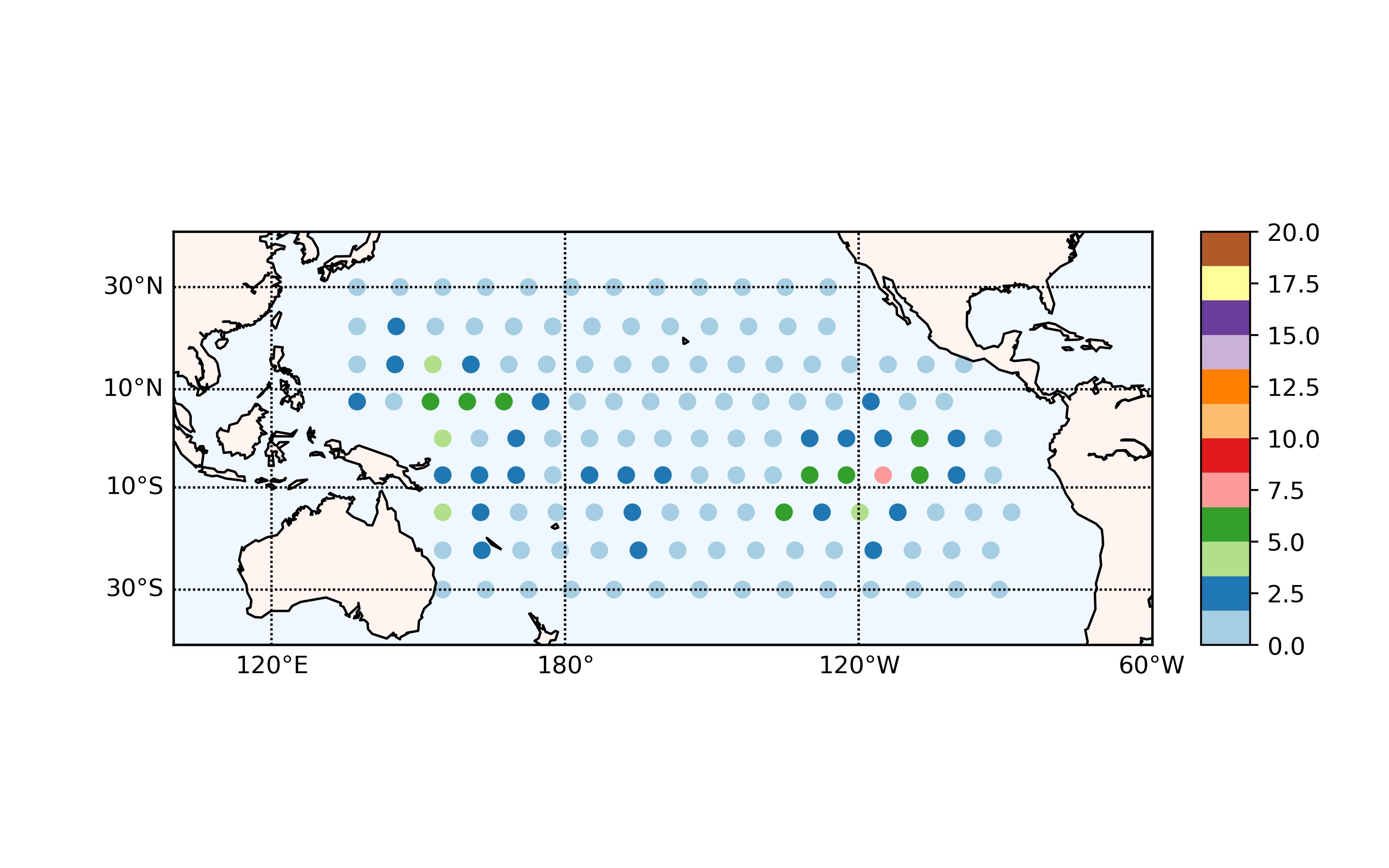} & \includegraphics[width=55mm,height=35mm]{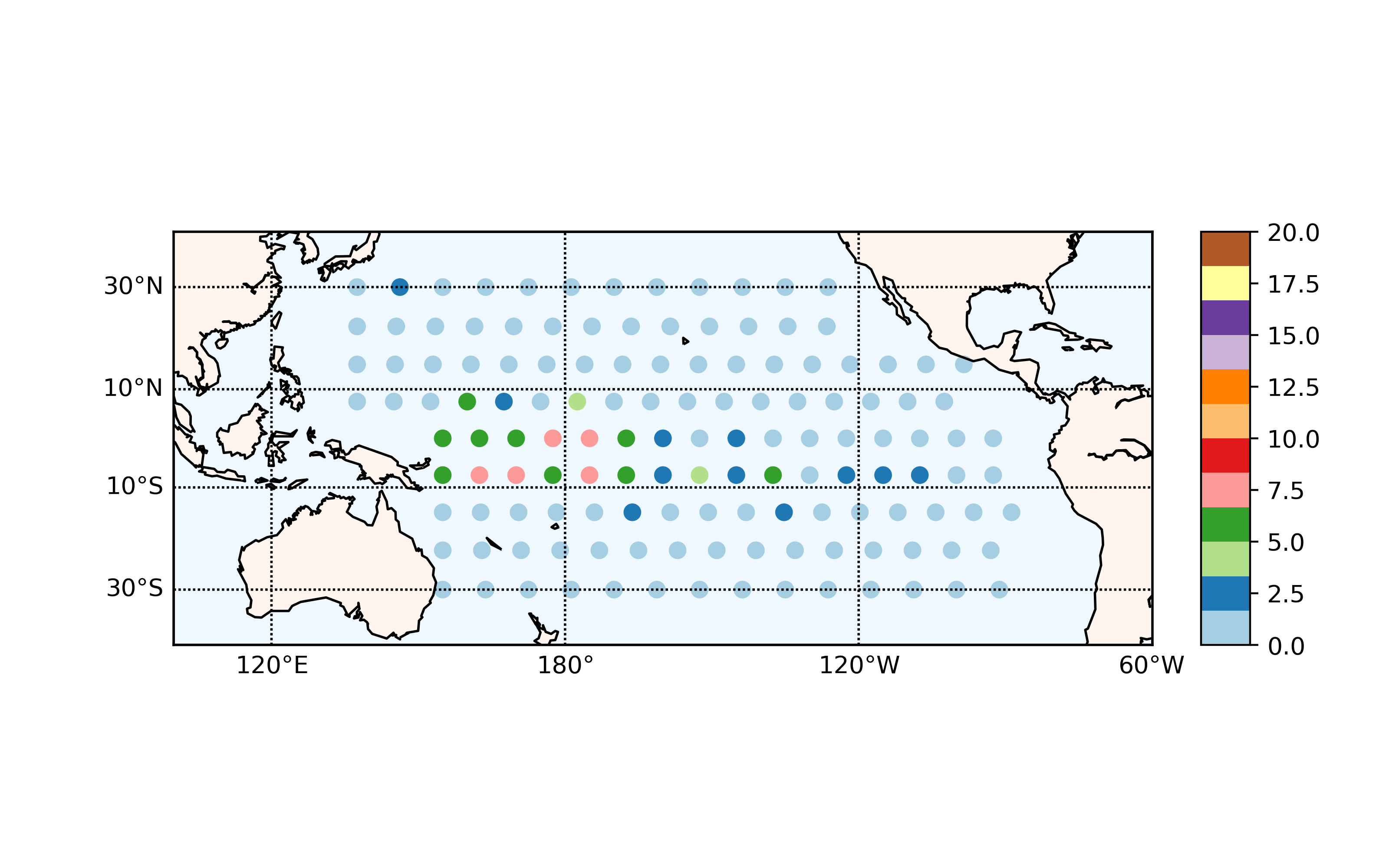} \\ \hline
     \vspace{-2cm} 111 \break (SST, SH, U Wind)  &  \includegraphics[width=55mm,height=35mm]{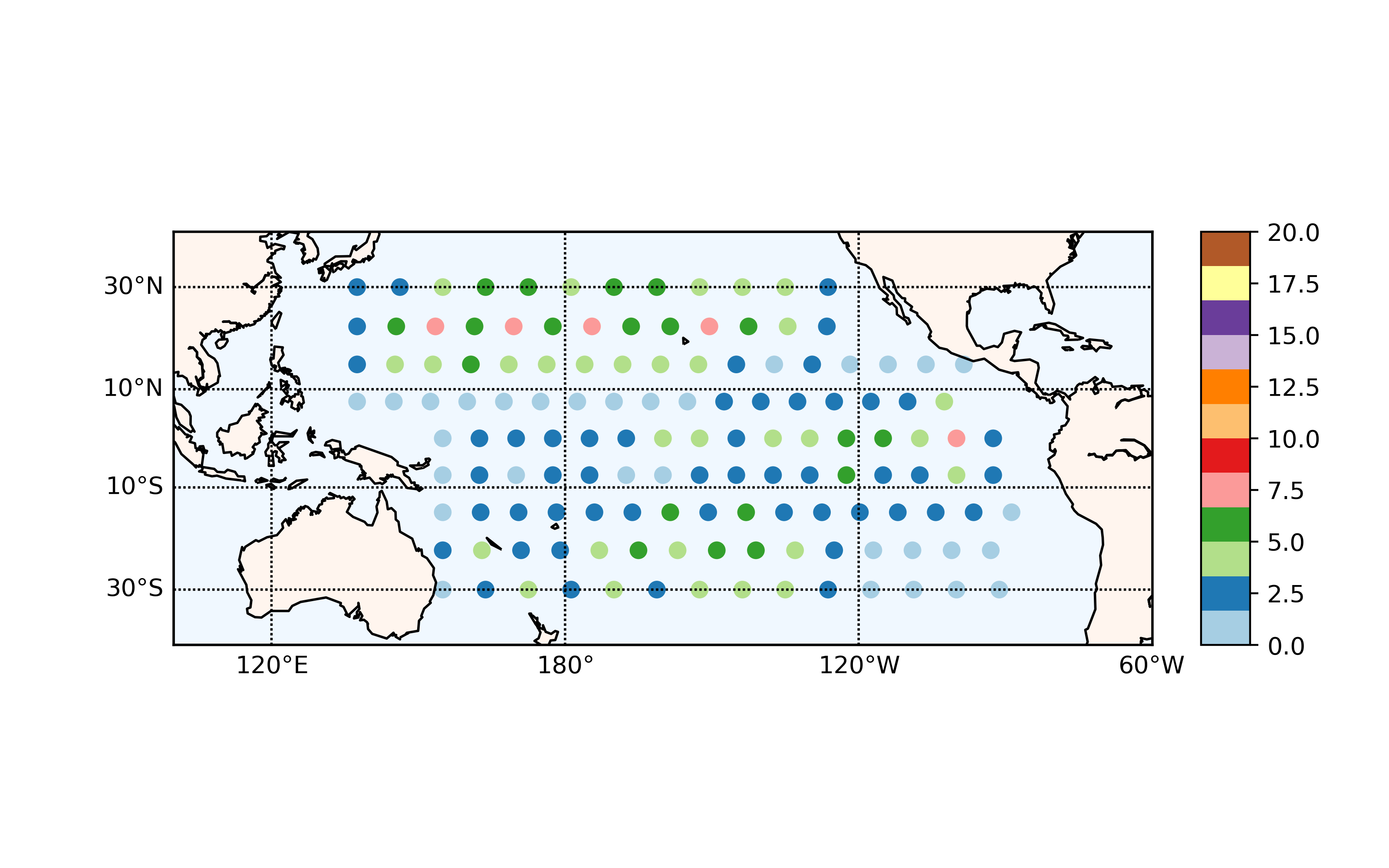} & \includegraphics[width=55mm,height=35mm]{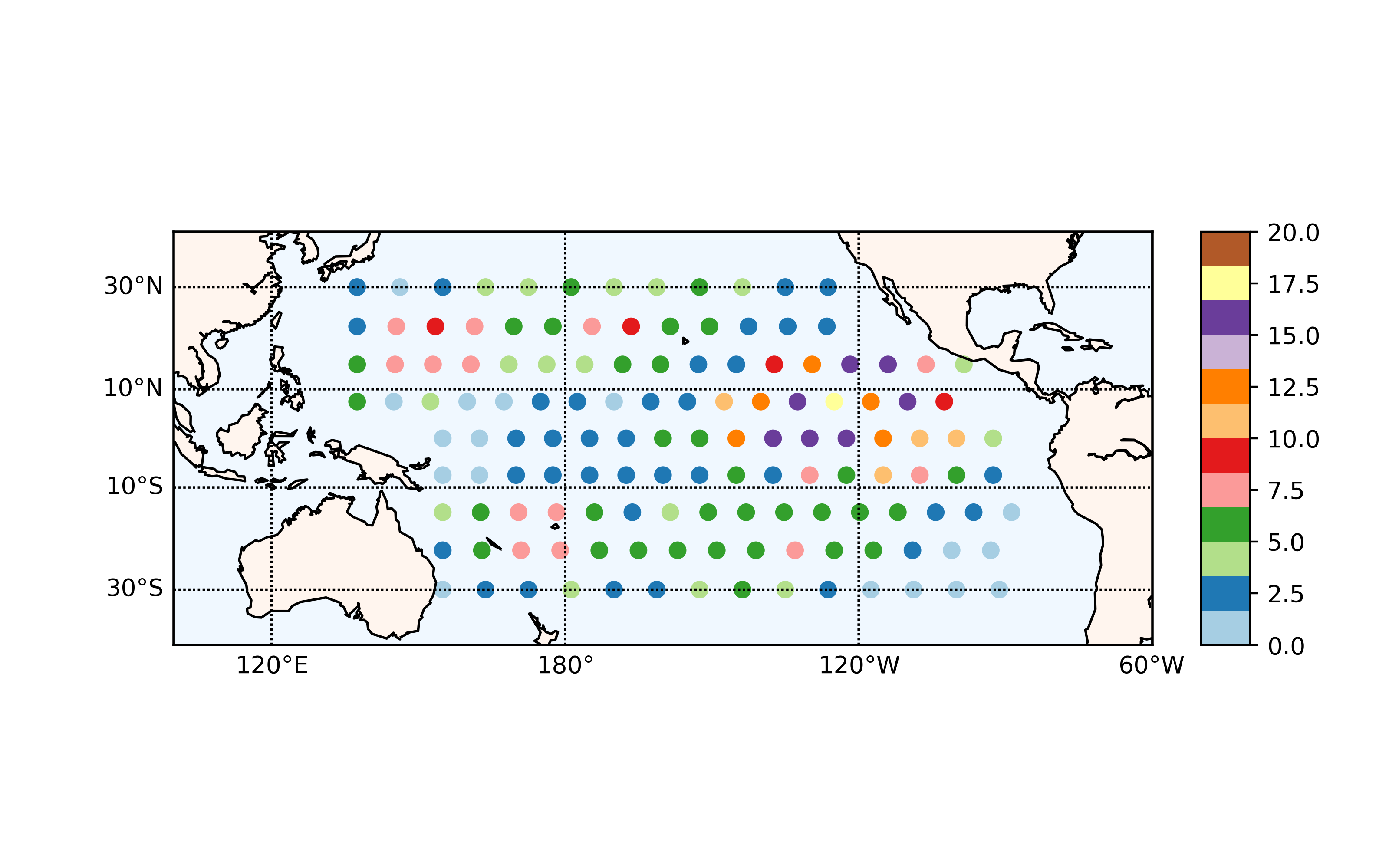}\\
     \hline
     
  \end{tabular}  
     
\caption{Multidegree of year 1981 (Indicator Year) and 1982 (El Niño year) at 0.2 threshold for different $\vec{m}$ values is given.  This analysis gives the significance of various nodes in our studied region for different $m-values$. Notably, a marked increase in the multidegree of nodes during the El Niño year suggests heightened interconnectivity and influence within this period. Furthermore, the findings indicate that while the tropics and equatorial regions are of paramount importance in the indicator year, the eastern Pacific Ocean emerges as a crucial area during the El Niño phenomenon. }
 
\label{fig:6}
\end{figure}

The multidegree for the combinations (011,110,111) in indicator (1981), and El Niño year (1982) is displayed in Fig. \ref{fig:6}. This allows us to observe the most influential nodes by displaying the nodes with the highest node degree. In this case, we can compare the significance of each node by looking at the specific values. The multidegree values are higher during El Niño years than in indicator years. When considering the combination of sea surface temperature (SST) and specific humidity (SH), it becomes clear that the change in multidegree values from the indicator to the El Ni\~no year is very prominent. Single-variable combinations (100,010) shows this pattern, but it is not as distinct. The multidegree of the indicator year network is small for the equatorial and tropical regions and zero everywhere else. While, during the El Ni\~no year, the multidegree is higher in the eastern Pacific Ocean. There are other combinations (011,111) for which we can see the changes in multidegree values from indicator to El Ni\~no. But this variation trend for multidegree is best seen in the SST-SH combination for 1982 and most of the El Niño episodes as compared to the other $m-values$.  

\subsection{Clustering Coefficient for Multiplex}
\begin{figure}[H]
\centering
   \subfigure[1981(Indicator Year)]{
    \includegraphics[width=4cm, height=20cm]{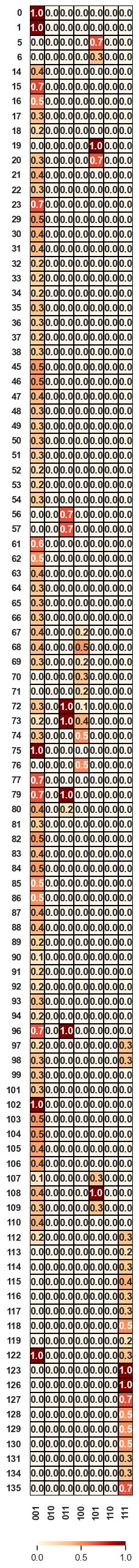}}
   \quad \subfigure[1982(El Ni\~no Year)]{\includegraphics[width=4cm,height=20cm]{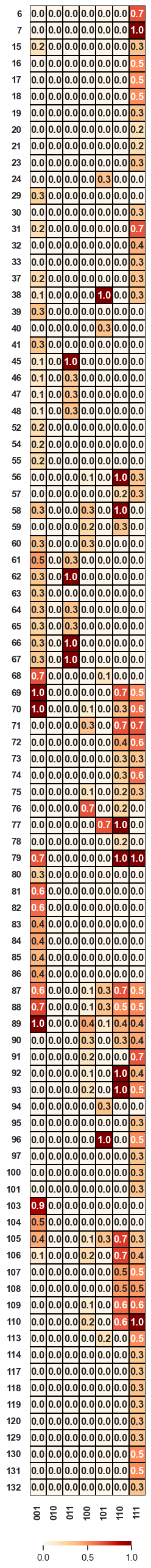}}
    \caption{Multi-Clustering coefficient for the years 1981 and 1982. Here, we notice that multi-clustering coefficient increases for 110 and 111 from indicator to El Ni\~no year.}
    \label{fig:7}
\end{figure}

The clustering coefficient indicates how many nodes tend to cluster together. It is calculated by taking the ratio of existing connections among a node's neighbors to the total potential connections among those nodes \cite{bib16}. In multiplex networks, where multiple types of relationships exist among the same set of nodes, the calculation of the clustering coefficient can be extended by using multi-adjacency matrices (defined using eq. \ref{multiadjacency_equation}), 
\begin{equation}
    C_i^{y,\vec{m}}= \frac{\sum_{jk}A_{ij}^{y,\vec{m}}A_{jk}^{y,\vec{m}}A_{ki}^{y,\vec{m}}}{d_i^{y,\vec{m}}(d_i^{y,\vec{m}}-1)}
\end{equation}.
 Fig. \ref{fig:7} shows the clustering coefficient for different combinations of $m-values$, and from this we notice the 110 combination has the highest values of the clustering coefficients for the El Ni\~no year wheras for indicator year there is no clustering. 

 The analysis presented in the Fig. \ref{fig:7}
 illustrates the clustering coefficients across various $m-values$. A comparison between different $m-values$ reveals that 110 and 111 exhibit elevated clustering coefficients during El Niño years relative to the indicator year, especially for the nodes in the equator, which again shows that during the El Niño year, the multiplex network becomes dense near the equator.
 The value of the clustering coefficient for nodes in the tropical region (105 to 110) and in the equatorial region (55 to 59, 69 to 77) are near value 1 (reddish colour) for the El Ni\~no year in Fig. \ref{fig:7}. Hence, the cluster formation can be easily seen during El Ni\~no year.

\section{Conclusion}
El Niño is a climatic event when there is an unusual increase in SST of the equatorial Pacific Ocean. This phenomenon arises due to fluctuations in several climatic variables, like Surface Pressure, U-wind and Specific Humidity. We noticed by the density distribution of the correlation coefficient that for SP, the histogram is wide as compared to other three variables. Hence, we are not using SP, because if we use this, the high density of SP may largely reflect layer density rather than physically meaningful coupling. We construct a multiplex network which captures the relationship between all these 3 variables as 3 layers, each representing one of the variables. First, we make a multi-adjacency matrix for different values of $\vec{m}$ on yearly windows. 

The analysis of the interdependencies among the three variables reveals significant trends when examining multilinks across various values of $\vec{m}$ at different thresholds. Notably, a pattern emerges for the $m-value =110$ in relation with the El Niño event. The multilinks are considerably high during the El Niño event. For its preceding indicator year, the multilinks are low compared to both El Niño and normal years. We notice this trend for the El Niño episode of the years 1982-1983 in Fig. \ref{fig:3}. This trend is seen for 12/15 episodes in the analysis period.

Another analysis we conduct is of the link overlap, which tells us how many common links are present between any two layers. This provides an inference on the degree of interconnection between any two layers. We notice that the link overlap for (SST, SH) shows the same trend as the multilink, that is,  it decreases for the indicator year and then again increases for El Niño year.  

Now, to identify the most significant locations, we examine the multidegree in Fig. \ref{fig:6}. From this, we can see that the multidegree also follows a trend, where it is considerably higher for El Niño compared to the indicator year. For the indicator year, we find that the significant locations are either in the tropics or near the equator.
Next, we notice that the clustering coefficient for the points in the equator and southern tropical region increases for 110 (SST \& SH), corresponding to the El Niño year, showing that these regions cluster together during El Niño episodes. Also, when we look at the $m-value$ 111 (SST ,SH \& U-Wind ) the important geographical points are also in the equator and tropical regions, giving almost similar nodes with some extra nodes, which shows that the cluster is bigger when observing the 111 combination.  

An important outcome of our study is that
 the combination (SST \& SH) is the most important of the combinations studied, followed by (SH \& U-Wind). The ranking for importance of combinations is $110\rightarrow 011 \rightarrow 111$ and the other combinations by using the trend plots (for example see  Fig. \ref{fig:4} for 110 which gives 12/15 correct predictions).  It is crucial to consider these combinations when creating models for El Niño events. 
This method can pinpoint key variables and key Pacific Ocean locations for the El Niño phenomenon. All the above results show a clear correlation between sea surface temperatures and atmospheric conditions, showing their complex interaction. This study suggests an El Niño may occur in 2026. In Fig. \ref{fig:4}, you can see that the number of multilink 110 decreases for the year 2025, in a similar way as previous indicator years under the analysis window. Based on this pattern of indicator years, we say that El Niño may occur in year 2026. By analysing the data, researchers can better predict the onset and impact of El Niño events, ultimately aiding in the development of more effective mitigation strategies. 

At present, this multiplex approach serves as a coarse-grained preliminary step in integrating the various factors that influence this complex climatic system. In the future, there are numerous avenues for generalisation; notably, incorporating inter-layer interactions within this framework is essential. We have utilised a yearly moving window in our analysis; however, employing a 3- or 6-month moving window could be advantageous for examining weak El Niño episodes and La Niña episodes. 

As a future perspective, we believe that the approach outlined in the manuscript can be used to analyse other oceanic and atmospheric patterns, such as the La Niña phenomenon, monsoonal shifts, the impact of the El Niño phenomenon on various regions, etc. By broadening this method (for example, including SP by scaling the data, etc.), researchers may achieve deeper insights into global climate variability and modelling, as well as enhance predictive capabilities for various climate-related events.

\bmhead{Acknowledgments}
P. Jain acknowledges CSIR for the research fellowship.
N. Deo acknowledges ANRF-SERB for the research grant (CRG/2023/004887). We would like to thank Prof. Sanjay Jain and Dr. Pradeep Bhadola for helpful discussions. 
\bmhead{Data declaration}  ERA5 data is available at ECMWF's climate data store \cite{bib18}. Filtering of data is done. Filtered data can be made available at a reasonable request to recreate the results.

\bibliography{multiplex}
\bibliographystyle{unsrt}
\end{document}